\documentclass[11pt,a4paper]{article}
\usepackage[T1]{fontenc}
\usepackage[utf8]{inputenc}
\usepackage{mathptmx}
\usepackage[margin=2.4cm]{geometry}
\usepackage{amsmath,amssymb,amsthm}
\usepackage{booktabs}
\usepackage{graphicx}
\usepackage{caption}
\usepackage[authoryear,round]{natbib}
\usepackage[hidelinks]{hyperref}
\usepackage{setspace}
\usepackage[title]{appendix}
\usepackage{fancyhdr}
\fancypagestyle{plain}{\fancyhf{}\fancyfoot[C]{\footnotesize\thepage}}

\newtheorem{lemma}{Lemma}
\theoremstyle{remark}
\newcommand{\lR}{lR^{2}}
\title{\textbf{Tail Weight Beyond Volatility:\\ The Lepto Ratio of U.S. Daily Stock Returns, 1926-2026}}
\author{Vassilis Polimenis\\ {\small Institute of Business Administration -- Karachi}\\ {\small \href{mailto:polimenis@yahoo.com}{polimenis@yahoo.com}}}
\date{November 2026}
\begin{document}
\maketitle
\begin{abstract}
\noindent Lepto-regression, a regression tree of a variable on itself, splits sample variance into a macro-variance that no tree of a given depth can exceed and a residual lepto-variance. We study the 1-bit lepto ratio, lepto-variance as a share of total variance, in each of 100 fiscal years of daily U.S.\ market excess returns, 1926--2026. First, the Gaussian lepto ratio is $1-2/\pi\approx36.34\%$, the optimal-grouping constant of \citet{Cox1957}, and for any distribution, and exactly in any sample, the lepto ratio is bounded above by $1-G^2$, where $G$ is Geary's ratio. Second, the annual lepto ratio is a scale-free measure of tail weight, explained by log-kurtosis ($R^2=0.81$) and better by $1-G^2$ ($R^2=0.93$), but not by volatility, skewness or time. Third, standardizing returns by ex-ante GARCH and GJR-GARCH-$t$ volatility removes only 25--31\% of the within-year excess over the Gaussian benchmark, against about 61\% of the excess of the pooled 58\% ratio: across years the ratio mainly reflects volatility differences, within years fat-tailed, jump-like shocks. The standardized ratios match the fitted Student-$t$ ($\nu\approx6$) on average but reject it in 22 of 100 years, in both directions: tail shape varies over time.

\end{abstract}

	\section{Introduction}
Regression models are the standard tool for explaining a continuous target such as stock returns. In factor regressions, such as those on the size (SMB) and value (HML) factors of \citet{FamaFrench1993}, residual variance depends on the chosen factors; adding factors lowers it, at the risk of over-fitting.

Regression trees (RTs) are a non-parametric alternative that partition the sample recursively and assign each leaf the mean of its observations \citep{Breiman1984}. They capture nonlinear relations and are the building blocks of random forests and gradient-boosted trees. \citet{Polimenis2022,Polimenis2024} observes that the best feature for splitting a target, in terms of mean squared error, is always the target itself. Regressing a variable on itself with an RT, termed \emph{lepto-regression}, therefore gives an upper bound on the variance any feature set can explain at a given depth. The residual is the \emph{lepto-variance}, a model-free measure of sample structure beyond the resolving power of any tree of that depth.

There is also a risk-management motivation: practitioners have long sought model-free measures of return variability. The VIX \citep{Whaley1993,Demeterfi1999} is the best-known example, but its construction is neither simple nor intuitive \citep{Polimenis2025}. Lepto-variance offers a simple, model-free alternative that can be computed from any sample of returns.

For 96 years of daily U.S.\ market returns, \citet{Polimenis2024} finds that 58\% of total variability is 1-bit lepto-variance, variance that no single split on any factor can remove. \citet{Polimenis2025} asks what this number means. Using simulated normal samples, he finds that the lepto ratio converges to about 36.3\% in large Gaussian samples, and that in small samples it is correlated with excess kurtosis but orthogonal to sample variance and skewness. Whether these relations hold for skewed, fat-tailed return data is left open; we take up that question with 100 fiscal years of daily U.S.\ market excess returns.

We make three contributions. First, we identify 1-bit lepto-regression of a normal variable with the optimal grouping problem of \citet{Cox1957}, so the Gaussian lepto ratio is $1-2/\pi\approx0.3634$ (Lemma~\ref{lem:gauss}), a closed form for the simulation value of \citet{Polimenis2025}. Lemma~\ref{lem:geary}, our main theoretical result, proves that for any distribution, and exactly in any sample, the lepto ratio is bounded above by $1-G^2$, where $G$ is Geary's (\citeyear{Geary1935}) ratio. Second, in real data the annual lepto ratio is a scale-free measure of tail weight, explained by log-kurtosis and, better, by $1-G^2$, but not by volatility, skewness or time. Third, we test whether the excess of the lepto ratio over the Gaussian level is caused by volatility clustering within the year. Standardizing daily returns by ex-ante GARCH(1,1) conditional volatility \citep{Bollerslev1986} and its asymmetric Student-$t$ variant removes only 25--31\% of the excess; the remainder reflects fat-tailed, jump-like innovations whose tail shape varies over time.

Sections~\ref{sec:lit}--\ref{sec:theory} review the literature, define lepto-variance and state the theory; Sections~\ref{sec:data}--\ref{sec:emp} present the data and the determinants of the ratio; Sections~\ref{sec:garch}--\ref{sec:vc} the standardization methodology, tests and results; Section~\ref{sec:disc} discusses robustness and Section~\ref{sec:concl} concludes.

\section{Literature review}\label{sec:lit}
\paragraph{Lepto-variance.} \citet{Polimenis2022} introduces the $k$-bit lepto-variance $\lambda_k^2$ as the variance that cannot be removed by any regression tree of depth $k$, and the macro-variance $\mu_k^2$ as its complement, so that $\sigma^2=\mu_k^2+\lambda_k^2$. The key step, from \citet{Fisher1958}, is that a sorted split always minimizes the residual sum of squares, so the target is the best splitting feature. \citet{Polimenis2024} names the procedure lepto-regression and applies it to daily U.S.\ market returns from July 1926 to June 2022 (25,272 days). The optimal 1-bit split is at $-0.264\%$ with a 30--70 balance; the lepto ratio is 58\% at depth one and 26.3\% at depth two, and a 1-bit tree on HML or SMB captures only 7.3\% or 5.1\% of the available macro-variance. \citet{Polimenis2025} studies the informational content of lepto-variance. For a continuous uniform distribution the lepto ratio is exactly 25\%, connecting to the 6~dB-per-bit rule of uniform quantization \citep{Bennett1948,Oliver1948}. In simulated $N(0,1)$ samples of size 100 the lepto ratio averages 35.3\%, correlates 0.78 with excess kurtosis and is orthogonal to sample variance and skewness; in samples of 10 million it converges to 36.3\%.

\paragraph{Grouping and quantization.} A one-split regression tree on a single variable solves the optimal two-group partition problem of \citet{Fisher1958} and the one-bit quantizer problem of signal processing. \citet{Cox1957} derives the optimal grouping of a normal variable, \citet{Max1960} and \citet{Lloyd1982} give the conditions for an optimal quantizer, \citet{Fleischer1964} and \citet{Trushkin1982} give conditions under which the optimum is unique, and \citet{GrayNeuhoff1998} survey the field; the Jenks natural-breaks method \citep{Jenks1971} addresses the same problem in cartography.

\paragraph{Tail weight and volatility clustering.} The heavy tails of stock returns were documented by \citet{Mandelbrot1963} and \citet{Fama1965} and are among the stylized facts surveyed by \citet{Cont2001}. Kurtosis is the usual measure but depends on the fourth moment and is dominated by single extreme days. \citet{Geary1935} proposes the ratio of mean absolute deviation to standard deviation as a test of normality; it equals $\sqrt{2/\pi}\approx0.798$ for a normal and falls as tails thicken. Fat unconditional tails also arise from a mixture of normals with varying variance \citep{Clark1973}, formalized by ARCH and GARCH \citep{Engle1982,Bollerslev1986}; \citet{Bollerslev1987} finds fat-tailed innovations even after conditioning, and \citet{GJR1993} add the leverage effect.

\section{Lepto-variance: definitions and interpretation}\label{sec:def}
\paragraph{Definitions.} To define sample lepto-variance, let $x_1\le\dots\le x_n$ be a sorted sample with mean $\bar x$ and total variance (we prefer to think of total energy) $\sigma^2=n^{-1}\sum_i(x_i-\bar x)^2$. A 1-bit split at position $k$ sends the $k$ smallest observations to the left child $L$ and the rest to the right child $R$. Let $p=k/n$ be the sample fraction in $L$, $m_L,m_R$ the child means and $d=m_R-m_L$ the subtree distance. The between-child (explained) variance is
\begin{equation}
B(k)=p(1-p)\,d^2 .
\end{equation}
Because sorted splits are optimal \citep{Fisher1958,Polimenis2022}, the 1-bit macro-variance, lepto-variance and lepto ratio\footnote{We always use a 1-bit split, so for brevity we write $\lR$ instead of $\lR_1$.} are respectively
\begin{equation}\label{eq:lr}
\mu_1^2=\max_{1\le k<n}B(k),\qquad \lambda_1^2=\sigma^2-\mu_1^2,\qquad \lR=\frac{\lambda_1^2}{\sigma^2}=1-\frac{p^*(1-p^*)\,d^{*2}}{\sigma^2},
\end{equation}
with star values for the optimal split; the break point is the midpoint between $x_{k^*}$ and $x_{k^*+1}$. Writing the ratio as one minus the product of a split-balance term $4p^*(1-p^*)$ and a normalized distance $(d^*/2)^2/\sigma^2$ shows that $\lR$ depends only on the shape of the sample and is invariant to shifts and rescaling. For reference, the population lepto ratio is 25\% for a uniform distribution \citep{Polimenis2025}, 36.34\% for a normal (Lemma~\ref{lem:gauss}) and, by our simulations of two-million-draw samples, 43.7\% for a Student-$t$ with six degrees of freedom and 50.0\% for a Laplace distribution. Heavier tails put more variance in a few distant observations that two child means cannot represent.

\paragraph{What the lepto ratio measures.} Write the daily return as $r_t=\mu+\sigma_t z_t$, with conditional volatility $\sigma_t$ and an iid innovation $z_t$ of unit variance. Within a year, returns are then a \emph{scale mixture} of the innovation distribution over the path of $\sigma_t$, and two mechanisms can raise the lepto ratio above $1-2/\pi$. The first is changing volatility: even Gaussian innovations mixed over calm and turbulent weeks give fat tails, as for kurtosis, $K_r=K_z\,\mathrm E[\sigma_t^4]/(\mathrm E[\sigma_t^2])^2\ge K_z$ \citep{Clark1973}. The second is the shape of $z_t$ itself: intrinsically leptokurtic shocks, including jump-like days that are large relative to the volatility prevailing before them. Because $\lR$ is scale-invariant, the level of volatility in a year does not affect it; only its variation within the year and the innovation shape do. Dividing each return by a forecast of $\sigma_t$ formed from returns up to $t-1$ removes the first mechanism to the extent that volatility is forecastable, but not the second, since a genuine jump is by definition not anticipated by past returns. The lepto ratio of ex-ante standardized returns therefore measures the jump-like, intrinsically leptokurtic component \emph{beyond} changing volatility, and the fall from the raw to the standardized ratio measures volatility clustering. The 1-bit tree is a natural detector of jumps: when a few days stand far from the rest, the optimal split becomes lopsided and isolates them, as in fiscal 1987, when the left child holds only 2.8\% of the days. Since error in the volatility forecast adds a scale mixture of its own, the standardized ratio is, if anything, an upper bound on the intrinsic component.

\section{Theoretical results}\label{sec:theory}
The population analogue of $\lR$ replaces the sample by a random variable $X$ with mean $\mu$, variance $\sigma^2$ and distribution $F$. A split at threshold $c$ sends a fraction $p=F(c)$ to the left subtree, and the macro-variance is the supremum over $c$ of $p(1-p)\left(\mathrm E[X\mid X>c]-\mathrm E[X\mid X\le c]\right)^2$.

\subsection{The Gaussian benchmark}
\begin{lemma}[\citealp{Cox1957}]\label{lem:gauss}
If $X\sim N(\mu,\sigma^2)$, the optimal 1-bit split lies at the mean, $p^*=1/2$, and is unique; the child means are $\mu\pm\sigma\sqrt{2/\pi}$, and
\begin{equation}
\lR=1-\frac{2}{\pi}\approx0.3634 .
\end{equation}
\end{lemma}

\noindent The result is due to \citet{Cox1957}, who derives the optimal grouping of a normal variable into a given number of groups so as to minimize the loss of information from grouping; for two groups the optimal boundary is the mean and the group means are $\mu\pm\sigma\sqrt{2/\pi}$. In signal processing the same constant is the minimum distortion of the optimal one-bit Gaussian quantizer \citep{Max1960}. Uniqueness of the optimum follows from the log-concavity of the normal density \citep{Fleischer1964,Trushkin1982}. We claim no novelty for the result itself. What is new is the identification: macro-variance is the between-group variance of Cox's optimal grouping, and lepto-variance the within-group variance he minimizes. For completeness, Appendix~\ref{app:proof} gives a short self-contained proof in lepto-regression notation.

In finite samples the ratio is slightly lower: in 10,000 simulated $N(0,1)$ samples of 250 observations the mean sample lepto ratio is 0.3596 (standard deviation 0.021), because choosing the split within the sample inflates the explained variance. The 35.3\% that \citet{Polimenis2025} reports for $n=100$ is consistent with this downward bias shrinking as $n$ grows.

\subsection{The Geary bound}
\begin{lemma}[Geary bound]\label{lem:geary}
Let $X$ have finite variance $\sigma^2$, mean absolute deviation $\mathrm{MAD}=\mathrm E|X-\mu|$, Geary ratio $G=\mathrm{MAD}/\sigma$ and $p_0=P(X\le\mu)$. Then
\begin{equation}\label{eq:geary}
\lR\;\le\;1-\frac{G^2}{4p_0(1-p_0)}\;\le\;1-G^2 ,
\end{equation}
with equality in the first inequality if and only if the split at the mean is optimal, and in the second if and only if $p_0=1/2$. The same inequalities hold for any sample, with the empirical distribution in place of $F$.
\end{lemma}
\begin{proof}
Consider the split at the mean. Since $\mathrm E[X-\mu]=0$, $\mathrm E[(X-\mu)^+]=\mathrm E[(\mu-X)^+]=\mathrm{MAD}/2$. The left child mean therefore lies $\mathrm{MAD}/(2p_0)$ below $\mu$ and the right child mean $\mathrm{MAD}/[2(1-p_0)]$ above it, so $d_0=\mathrm{MAD}/[2p_0(1-p_0)]$ and
\begin{equation}
B_0=p_0(1-p_0)\,d_0^2=\frac{\mathrm{MAD}^2}{4p_0(1-p_0)}\;\ge\;\mathrm{MAD}^2,
\end{equation}
since $4p_0(1-p_0)\le1$. The optimal split explains at least as much, $\mu_1^2\ge B_0$; dividing by $\sigma^2$ and subtracting from one gives both inequalities. For a sample, the split between the last observation at or below $\bar x$ and the first above it is one of the candidate sorted splits, so the argument applies unchanged.
\end{proof}

For the normal, $G=\sqrt{2/\pi}$ and $p_0=1/2$, so~\eqref{eq:geary} holds with equality and reproduces Lemma~\ref{lem:gauss}. More generally, $1-G^2$ is the lepto ratio of a tree that is \emph{forced} to split at the mean, and $\lR$ is the lepto ratio of the tree that is free to choose its split. The lepto ratio is thus a tree-based analogue of Geary's test statistic, and the distance below the bound measures how far the optimal split departs from a balanced split at the mean.

\subsection{Lepto ratio, Geary's ratio and kurtosis}\label{sec:compare}
All three are location- and scale-invariant measures of shape, so their orthogonality to sample variance in Gaussian samples, reported for the lepto ratio by \citet{Polimenis2025}, is not distinctive: by Basu's (\citeyear{Basu1955}) theorem any such statistic of an iid normal sample is independent of the sample mean and variance. The advantages of the lepto ratio lie elsewhere. First, it needs only a finite variance. Population kurtosis needs a finite fourth moment and the sampling variance of sample kurtosis a finite eighth; for Student-$t$ innovations with $\nu\approx6$, as estimated below, moments exist only below order six, so sample kurtosis is erratic from year to year. Second, it is less sensitive to single days: it is bounded in $[0,1]$ and responds to an extreme day only through the optimal split and the child means, not through a fourth power. Dropping 19 October 1987 from fiscal 1987 lowers the lepto ratio by about 5\%, the Geary term $1-G^2$ by about 15\% and excess kurtosis by about 73\%. Third, it has a closed-form Gaussian anchor and a direct reading: the share of variance that the best one-bit summary of the data leaves unexplained. Fourth, the optimal split carries information that neither moment measure has: the left share $p^*$, the break point and, by Lemma~\ref{lem:geary}, the gap below $1-G^2$, which shows whether tail weight comes from a balanced spread or from a small cluster of extreme days. Geary's ratio, the lepto ratio of a split fixed at the mean, cannot make this distinction. Finally, the measure extends to deeper trees, giving a hierarchy of $k$-bit measures.

\section{Data}\label{sec:data}
We use the percentage daily U.S.\ market excess return (Mkt-RF, from the Fama/French 3 Factors [Daily] file of Kenneth French's data library) from 1 July 1926 to 30 June 2026: 26,274 trading days. The sample is divided into 100 fiscal years running from 1 July to 30 June, labeled by their starting year. Years contain between 228 and 302 trading days (median 253); the early years include Saturday sessions. For each year we compute the 1-bit lepto-regression of Section~\ref{sec:def}, the mean, skewness, excess kurtosis $\kappa$, non-excess kurtosis $K=\kappa+3$, and the mean absolute deviation around the mean.

\begin{table}[ht]\centering\small
\caption{Summary statistics of annual 1-bit lepto-regression results, fiscal years 1926--2025.}\label{tab:sum}
\begin{tabular}{lcccc}\toprule
Statistic & Mean & Median & Min & Max\\\midrule
Lepto ratio $\lR$ & 0.451 & 0.443 & 0.324 (1976) & 0.637 (1939)\\
Total energy $\sigma^2$ (\%$^2$) & 1.130 & 0.605 & 0.172 (1964) & 7.876 (2008) \\
Excess kurtosis $\kappa$ & 3.66 & 2.03 & $-0.50$ (1976) & 35.6 (1987)\\
Mean absolute deviation (\% per day) & 0.685 & 0.574 & 0.295 (1964) & 2.055 (1932)\\
Optimal left child $p^*$ & 0.407 & 0.417 & 0.028 (1987) & 0.730 (1984)\\\bottomrule
\end{tabular}
\end{table}

Mean daily variance is almost twice its median because of the very high energy in a few crisis years (1931, 1932, 2008). Annual lepto ratios average 45\%, well below the 58\% pooled ratio that \citet{Polimenis2024} reports for the 96-year 1926--2022 sample; applying lepto-regression to our pooled data gives 57.8\% for 1926--2026. Pooling mixes calm and turbulent years, and that mixture of variances adds kurtosis, which the lepto ratio registers; Section~\ref{sec:vc} quantifies this.

\section{What explains the lepto ratio}\label{sec:emp}
The annual lepto ratio is explained by tail weight, measured by kurtosis or, more precisely, by Geary's ratio. Table~\ref{tab:uni} reports univariate associations across the 100 years; all regressions use heteroskedasticity-robust (HC1) standard errors \citep{White1980,MacKinnonWhite1985}.

\begin{table}[ht]\centering\small
\caption{Univariate association of the annual lepto ratio with candidate explanatory variables, 1926--2025.}\label{tab:uni}
\begin{tabular}{lccc}\toprule
Variable & Pearson $r$ & Spearman $\rho$ & $R^2$\\\midrule
$1-G^2$ (Geary bound) & 0.96 & & 0.93\\
$\ln K$ (log non-excess kurtosis) & 0.90 & 0.89 & 0.81\\
Excess kurtosis $\kappa$ & 0.79 & 0.89 & 0.63\\
Split balance $4p^*(1-p^*)$ & $-0.61$ & $-0.47$ & 0.37\\
Absolute skewness & 0.52 & 0.46 & 0.27\\
Left share $p^*$ & $-0.50$ & $-0.40$ & 0.25\\
Break point & $-0.50$ & $-0.34$ & 0.25\\
Skewness & $-0.38$ & $-0.36$ & 0.14\\
$\ln\sigma^2$ (log total energy) & 0.21 & 0.13 & 0.04\\
Calendar year & $-0.17$ & $-0.18$ & 0.03\\\bottomrule
\end{tabular}
\end{table}

\begin{figure}[ht]\centering
\includegraphics[width=0.49\textwidth]{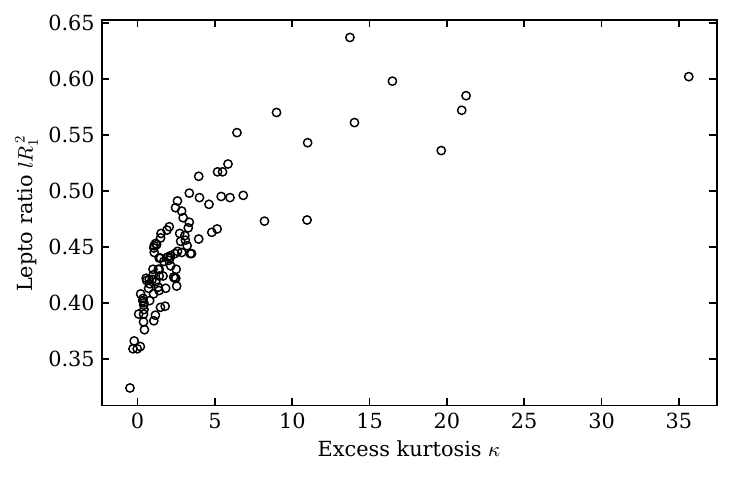}\hfill
\includegraphics[width=0.49\textwidth]{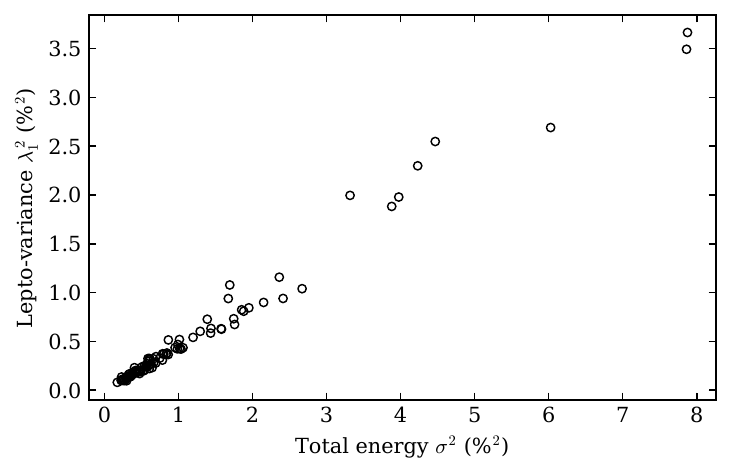}
\caption{Left: lepto ratio versus excess kurtosis. Right: lepto-variance versus total energy. Annual, 1926--2025.}\label{fig:k}
\end{figure}

\paragraph{Kurtosis.} The relation with kurtosis is strong and concave (Figure~\ref{fig:k}, left). As excess kurtosis moves from about 0 to 5, the ratio rises steeply, and it flattens beyond. Thus 1987 (excess kurtosis 35.6) has a lower ratio, 0.60, than 1939 (0.64 at 13.7). The natural specification is in log non-excess kurtosis, which is always positive and equals 3 for a normal:
\begin{equation}
\lR=\underset{(0.011)}{0.281}+\underset{(0.0067)}{0.0986}\,\ln K,\qquad R^2=0.81 .
\end{equation}
Doubling kurtosis raises the lepto ratio by about 0.07. Adding skewness, log total energy and a time trend raises $R^2$ only to 0.83, with none of the added terms significant ($|t|<1.6$). Skewness appears related in Table~\ref{tab:uni} only because crash years are extreme in both moments, as in 1987 (skewness $-3.6$). This extends to real, skewed data the orthogonality to skewness that \citet{Polimenis2025} finds in normal samples. The lowest ratios (1976, 1975, 2004, 1968) are within simulation noise of the Gaussian level. Mapping each year's kurtosis to the population lepto ratio of a Student-$t$ with that kurtosis predicts the observed ratio with correlation 0.885 and mean absolute error 0.031.

\paragraph{Scale invariance.} Lepto-variance is proportional to total energy (Figure~\ref{fig:k}, right): the correlation is 0.990 and a regression through the origin gives $\lambda_1^2=0.472\,\sigma^2$ with $R^2=0.987$. In logs, the slope of $\ln\lambda_1^2$ on $\ln\sigma^2$ is 1.029 (HC1 se 0.0145). The test of a unit slope gives $t=2.00$ ($p=0.048$; with HC3 standard errors $p=0.054$), a borderline rejection of no economic importance: a slope of 1.029 means that doubling total energy raises the lepto ratio by about 2\% of its level. Given $\ln K$, log total energy has no significant effect on the ratio. Volatility sets the level of lepto-variance; shape sets its share.

\begin{figure}[ht]\centering
\includegraphics[width=0.49\textwidth]{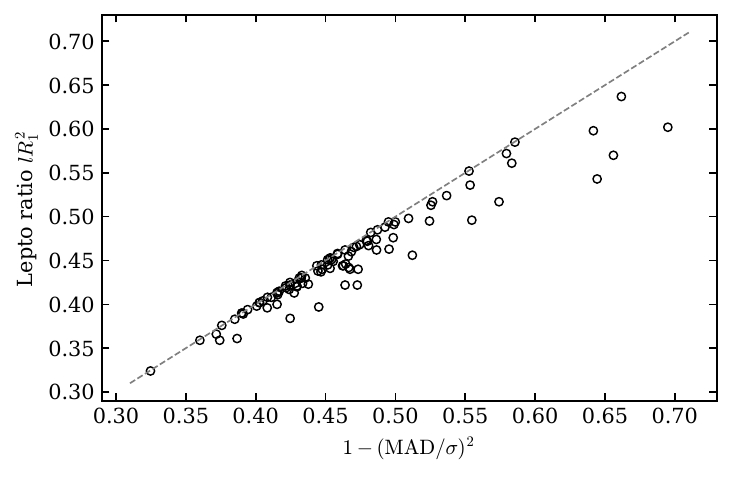}\hfill
\includegraphics[width=0.49\textwidth]{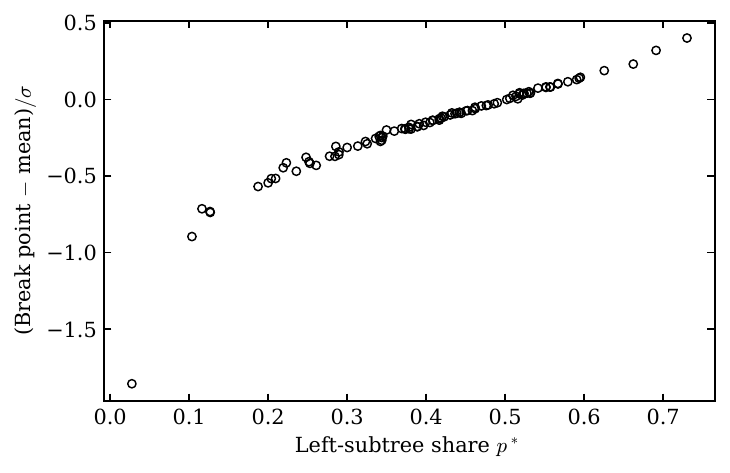}
\caption{Left: lepto ratio versus $1-(\mathrm{MAD}/\sigma)^2$; by Lemma~\ref{lem:geary} no point can lie above the dashed 45$^\circ$ line. Right: standardized break point versus left-subtree share $p^*$. Annual, 1926--2025.}\label{fig:g}
\end{figure}

\paragraph{The Geary bound.} Lemma~\ref{lem:geary} predicts that the lepto ratio lies on or below $1-G^2$, with $G=\mathrm{MAD}/\sigma$ computed within each year. Figure~\ref{fig:g} (left) confirms this: no year exceeds the bound beyond rounding (largest overshoot 0.0004), and most years lie on it. The Geary term explains the lepto ratio better than kurtosis: correlation 0.963, slope 0.813 (se 0.040), $R^2=0.93$. With both regressors, $1-G^2$ dominates ($t=9.6$) and $\ln K$ becomes marginal ($t=2.5$). The distance below the bound is the split-balance effect of Lemma~\ref{lem:geary}; it correlates $-0.87$ with $4p^*(1-p^*)$. The years furthest below the bound all have lopsided splits: 1929 (gap 0.10, $p^*=12.7\%$), 1987 (0.09, 2.8\%), 2019 (0.09, 12.6\%), 1948 (0.06, 18.7\%) and 2017 (0.06, 10.4\%). In these years the tree isolates a small cluster of large down days that a balanced split at the mean would miss.

\paragraph{Split geometry.} The raw break point is only weakly related to the year's mean return (correlation 0.24). It lies below the mean in 72 of 100 years (binomial $z=4.4$, $p<0.0001$), with a median standardized distance $(\text{break point}-\text{mean})/\sigma$ of $-0.13$. Standardizing the break point collapses the years onto one curve (Figure~\ref{fig:g}, right; Spearman $\rho=0.998$ with $p^*$). This is partly mechanical, since the break point is the $p^*$-th sample quantile; the tree chooses where on the standardized quantile function to land. It is flatter than $\Phi^{-1}(p)$ in the middle ($-0.9$ versus $-1.28$ at $p\approx0.1$) and plunges at the left end, the signature of a peaked, fat-tailed distribution; the lowest point is 1987 ($p^*=0.028$, $-1.86$).

\section{Methodology: ex-ante volatility standardization}\label{sec:garch}
We standardize each daily return by an ex-ante estimate of its conditional volatility and recompute the annual lepto ratio. If the within-year excess were due only to changing volatility, standardization would return it to the Gaussian level; what survives is the intrinsic component of Section~\ref{sec:def}.

\paragraph{Model.} Let $r_t$ be the daily excess return in percent. Following \citet{Bollerslev1986}, the GARCH(1,1) model with constant mean is
\begin{equation}
r_t=\mu+\varepsilon_t,\qquad \varepsilon_t=\sigma_t z_t,\qquad z_t\overset{iid}{\sim}N(0,1),\qquad \sigma_t^2=\omega+\alpha\,\varepsilon_{t-1}^2+\beta\,\sigma_{t-1}^2 .
\end{equation}
The coefficient $\alpha$ governs the reaction to news, $\beta$ the persistence of past variance and $\omega$ the long-run level. Because $\sigma_t^2$ depends only on returns up to day $t-1$, it is a genuine one-step-ahead forecast.

\paragraph{Estimation.} The parameters $\theta=(\mu,\omega,\alpha,\beta)$ maximize the Gaussian log-likelihood over all 26,274 days,
\begin{equation}\label{eq:llg}
\ln L(\theta)=-\frac12\sum_{t=1}^{T}\left[\ln(2\pi)+\ln\sigma_t^2+\frac{(r_t-\mu)^2}{\sigma_t^2}\right],
\end{equation}
with the recursion started from a backcast of $\sigma_1^2$ (an exponentially weighted average of early squared residuals). The estimates are $\mu=0.0562$, $\omega=0.0137$, $\alpha=0.105$ and $\beta=0.884$. Persistence $\alpha+\beta=0.989$ implies a half-life of volatility shocks of $\ln 0.5/\ln(\alpha+\beta)\approx62$ trading days and a long-run variance $\omega/(1-\alpha-\beta)\approx1.22$ (daily volatility 1.11\%). Since the half-life is well under a year, volatility can vary substantially within a fiscal year, which is what the test requires.

\paragraph{The estimated mean under fat tails and leverage.} The estimate $\hat\mu=0.0562$ is almost twice the sample mean of 0.0311\% per day, a known property of likelihood estimation under heteroskedasticity. Ignoring the dependence of $\sigma_t^2$ on $\mu$, the first-order condition of~\eqref{eq:llg} is $\sum_t(r_t-\mu)/\sigma_t^2=0$, so $\hat\mu\approx\sum_t w_tr_t/\sum_t w_t$ with $w_t=1/\sigma_t^2$: a precision-weighted mean that downweights turbulent days. Because large negative returns raise subsequent volatility (the leverage effect) and crashes cluster in turbulent periods, the days that pull the sample mean down get small weights, and $\hat\mu$ exceeds the sample mean. GJR attributes more post-crash volatility to the asymmetry term $\gamma$, and its Student-$t$ likelihood further downweights days extreme even relative to $\sigma_t$, mostly negative ones, which tends to push $\hat\mu$ further up. The level of $\hat\mu$ matters little here. Within a year $\lR$ is shift-invariant and $\hat z_t=r_t/\hat\sigma_t-\hat\mu/\hat\sigma_t$, with $\hat\mu/\hat\sigma_t\approx0.05$ on a typical day, so $\hat\mu$ enters only through the variation of this small term, through $\varepsilon_{t-1}$ in the recursion and, for GJR, through the sign indicator: all second-order effects.

\paragraph{Student-$t$ likelihood and extreme days.} The GJR-GARCH-$t$ model \citep{GJR1993,Bollerslev1987} sets $\sigma_t^2=\omega+(\alpha+\gamma\,\mathbf 1[\varepsilon_{t-1}<0])\,\varepsilon_{t-1}^2+\beta\sigma_{t-1}^2$ with unit-variance Student-$t(\nu)$ innovations, so each day contributes $\ell_t=\text{const}-\tfrac12\ln\sigma_t^2-\tfrac{\nu+1}{2}\ln[1+z_t^2/(\nu-2)]$ to the log-likelihood. The estimates are $\omega=0.0108$, $\alpha=0.037$, $\gamma=0.117$, $\beta=0.894$ and $\nu=5.94$: a negative shock raises next-day variance by $\alpha+\gamma\approx0.154$ against 0.037 for a positive one, and the half-life of shocks is about 64 days. The robustness of the $t$ likelihood is clearest in its score:
\begin{equation}\label{eq:score}
\frac{\partial\ell_t}{\partial\mu}=\frac{w(z_t)\,z_t}{\sigma_t},\qquad \frac{\partial\ell_t}{\partial\sigma_t^2}=\frac{w(z_t)\,z_t^2-1}{2\sigma_t^2},\qquad w(z)=\frac{\nu+1}{\nu-2+z^2},
\end{equation}
whereas the Gaussian likelihood has $w(z)\equiv1$, so a day's influence grows like $z_t$ on the mean and $z_t^2$ on the variance parameters. Under the $t$, the location score $w(z)z$ is bounded, peaking at $|z|=\sqrt{\nu-2}\approx2.0$ and declining beyond, and the variance score $w(z)z^2$ is bounded by $\nu+1$. A typical day ($z=0$) has weight 1.76 and a day with $|z|=7$ only 0.13, so the crash of 19 October 1987 ($z\approx-7$) moves the variance parameters in proportion to $w(z)z^2-1\approx5.4$, against $z^2-1=48$ under the Gaussian likelihood. The $t$ model treats an extreme day as a tail draw, not as evidence of high volatility.

\paragraph{Standardized returns and genuine surprises.} The standardized return is
\begin{equation}
\hat z_t=\frac{r_t-\hat\mu}{\hat\sigma_t},\qquad \hat\sigma_t^2=\hat\omega+\hat\alpha\,(r_{t-1}-\hat\mu)^2+\hat\beta\,\hat\sigma_{t-1}^2 ,
\end{equation}
iid $N(0,1)$ (or unit-variance $t(\nu)$) if the model is correct; since $\lR$ is location- and scale-invariant within a year, only the day-by-day rescaling matters. Ex-ante timing is essential: each return is measured against the volatility expected before it, so a genuine surprise keeps its size. On 19 October 1987 the excess return was $-17.4\%$. After the declines of the preceding week, the forecast volatility was about 2.1\% under GARCH(1,1) and 2.5\% under GJR-$t$, roughly twice the long-run 1.11\%, so $\hat z_t=-8.4$ and $-7.0$ respectively (against $-15.8$ at long-run volatility). The crash stays deep in the tail: probability of order $10^{-17}$ under a normal and $7\times10^{-5}$ under the fitted $t(5.94)$, about once in 55 years. A volatility estimate that included day $t$, such as a centered window or same-day realized measure, would put the crash in its own denominator, shrink extreme days mechanically and bias the test toward volatility clustering. With ex-ante forecasts, a tail survives standardization if, and only if, it was a genuine surprise.

\paragraph{Alternative volatility filters.} Two simpler filters also use information up to $t-1$ only. The RiskMetrics EWMA \citep{RiskMetrics1996}, $\sigma_t^2=\lambda\sigma_{t-1}^2+(1-\lambda)\varepsilon_{t-1}^2$ with $\lambda=0.94$, is GARCH(1,1) with $\omega=0$, $\alpha=0.06$, $\beta=0.94$: shocks are permanent, there is no reversion to a long-run level and nothing is estimated. Its weights decay with a half-life of about 11 days, so it reacts, and forgets, faster than our GARCH. The rolling estimator uses the standard deviation of the previous 21 returns with equal weights; a large return keeps it elevated for exactly 21 days and then drops out abruptly (the ``ghost'' effect), and with 21 observations its sampling error is about a third of its value even for normal returns. One caveat applies: if $\hat\sigma_t$ measures $\sigma_t$ with error, $\hat z_t=z_t\sigma_t/\hat\sigma_t$ is a scale mixture with fatter tails than $z_t$. Noisier, shorter-memory filters should therefore remove less of the lepto ratio, because they add kurtosis of their own, not because volatility clustering matters less.

\paragraph{Inference.} Because the sample lepto ratio is biased downward in finite samples (Section~\ref{sec:theory}), all tests use simulated nulls matched to each year's length. For year $y$ with $n_y$ days we draw 10,000 iid $N(0,1)$ samples of length $n_y$, apply the same tree, and record the simulated ratios, with mean $m_y\approx0.3596$ and standard deviation $s_y\approx0.021$ for $n_y\approx250$.

\emph{Annual rejections.} For each year and series, the one-sided $p$-value is the share of simulated ratios at least as large as the observed one (one-sided, since fat tails raise the ratio). ``Reject 5\%'' in Table~\ref{tab:vc} counts the years with $p_y<0.05$, and ``Reject 1\%'' likewise. Under the null, and since years do not overlap, the count is approximately $\mathrm{Bin}(100,0.05)$, with mean 5 and standard deviation 2.2; ten or more rejections are significant at 5\% (probability 0.028), and we report the binomial probability of the observed count.

\emph{Pooled $z$.} To use the 100 years jointly, we compare the average ratio $\overline{\lR}=\frac1{100}\sum_y\lR_y$ with its null distribution. With independent years, the null average has mean $\bar m$ and standard deviation $\bar s$, and
\begin{equation}
z=\frac{\overline{\lR}-\bar m}{\bar s},\qquad \bar m=\frac1{100}\sum_y m_y,\qquad \bar s=\frac1{100}\Big(\sum_y s_y^2\Big)^{1/2}\approx0.0021;
\end{equation}
for raw returns, $0.091/0.0021$ gives $z=44.1$. This differs from the test on the pooled 1926--2026 sample in Section~\ref{sec:vc}, which computes one ratio from all 26,274 days and compares it with a null simulated at that length.

\emph{Raw versus standardized.} With $D_y$ the raw minus the standardized ratio of year $y$, the paired $t$-statistic is $\bar D/(s_D/\sqrt{100})$. We also report the Wilcoxon signed-rank test \citep{Wilcoxon1945}, which ranks the $|D_y|$ and is robust to crash years, and the share of years in which the ratio falls.

\emph{The model's own null.} Gaussian rejections of GJR-$t$ residuals are expected if innovations are Student-$t$. For this model we also simulate, for each year, the unit-variance $t(5.94)$ it implies and apply two-sided 5\% tests ($p$-value twice the smaller tail share), detecting tails both fatter and thinner than the model; 5 of 100 rejections are expected.

\section{Volatility clustering versus intrinsic fat tails}\label{sec:vc}
Volatility clustering explains only 25--31\% of the within-year excess of the lepto ratio over the Gaussian level (Table~\ref{tab:vc}). ``Share removed'' is the fall in mean excess relative to raw returns: for GJR-$t$, $1-0.0629/0.0910=31\%$.

\begin{table}[ht]\centering\small
\caption{Annual lepto ratios of raw and volatility-standardized returns against a simulated Gaussian null (mean 0.3596). Excess: mean ratio minus year-matched null mean. Reject 5\%/1\%: years, of 100, with one-sided simulated $p$-value below 5\%/1\% (about 5/1 expected; binomial $p<10^{-6}$ in every row). Pooled $z$: 100-year average against its simulated null (Section~\ref{sec:garch}).}\label{tab:vc}
\begin{tabular}{lcccccc}\toprule
Series & Mean $\lR$ & Excess & Share removed & Reject 5\% & Reject 1\% & Pooled $z$\\\midrule
Raw returns & 0.4505 & 0.0910 & & 88 & 79 & 44.1\\
GARCH(1,1)-normal & 0.4277 & 0.0681 & 25\% & 79 & 61 & 33.1\\
GJR-GARCH-$t$ & 0.4224 & 0.0629 & 31\% & 73 & 56 & 30.1\\
EWMA ($\lambda=0.94$) & 0.4345 & 0.0749 & 18\% & 81 & 69 & 36.3\\
Rolling 21-day & 0.4401 & 0.0806 & 11\% & 85 & 72 & 38.9\\\bottomrule
\end{tabular}
\end{table}

\paragraph{Gaussianity is rejected before and after standardization.} Raw returns reject the Gaussian null in 88 of 100 years at 5\% and 79 at 1\%, against 5 and 1 expected. After the strongest standardization, GJR-$t$, 73 years still reject at 5\% and 56 at 1\%, and the pooled $z$ falls only from 44.1 to 30.1.

\paragraph{Standardization lowers the ratio significantly but modestly.} With the GARCH filters the ratio falls in 73--74\% of years. Paired $t$-statistics of the raw-minus-standardized difference are 5.7 for GARCH-normal, 6.2 for GJR-$t$ and 4.3 for EWMA, and the Wilcoxon signed-rank test gives $p<10^{-4}$ in each case, so the reduction is not driven by a few crash years. The rolling 21-day estimator is weakest ($t=2.1$, Wilcoxon $p=0.15$), and EWMA removes 18\% against 25--31\% for the GARCH filters. This ranking matches the noise argument of Section~\ref{sec:garch}. GJR-$t$, with its asymmetric response to down moves, removes most.

\begin{figure}[ht]\centering
\includegraphics[width=0.66\textwidth]{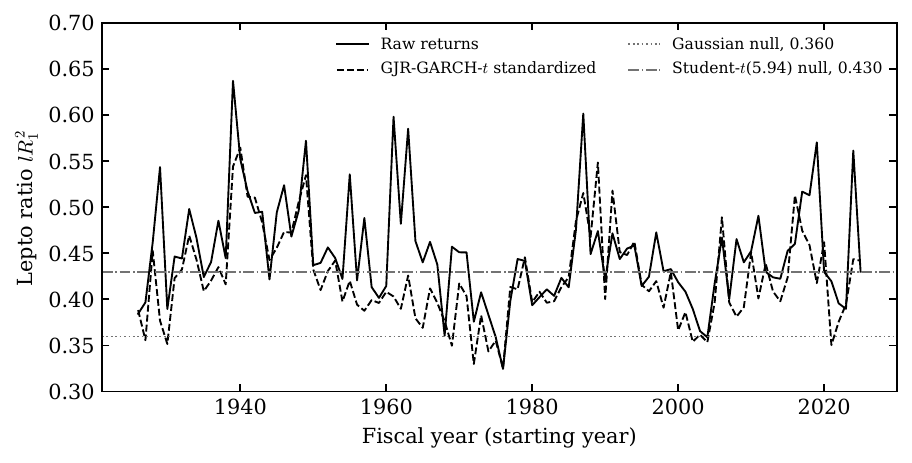}
\caption{Lepto ratio of raw and GJR-GARCH-$t$ standardized returns by fiscal year, with the simulated Gaussian (0.360) and Student-$t$(5.94) (0.430) null means.}\label{fig:ts}
\end{figure}

\paragraph{The residual excess matches Student-$t$ innovations on average.} The GJR-$t$ model implies $t(5.94)$ innovations, whose simulated lepto ratio for samples of about 250 days is 0.4296 (population value 0.438). The observed mean for the standardized residuals, 0.4224, is close (pooled $z=-2.1$): on average the residuals are marginally less fat-tailed than the fitted $t$. The standardized ratio tracks the raw ratio and stays above the Gaussian level almost throughout (Figure~\ref{fig:ts}).

\paragraph{But tail shape varies over time.} The average fit conceals large deviations in individual years. Against the model's own $t(5.94)$ null, two-sided tests reject in 22 of 100 years, against 5 expected (binomial $p\approx4\times10^{-9}$): about 10 years have standardized tails fatter than the model, and 12 thinner. The deviations are persistent. The mean standardized lepto ratio is 0.495 in the 1940s and 0.383 in the 1970s, so regimes of tail shape last about a decade. Could the GJR-$t$ volatility simply adapt too slowly? Table~\ref{tab:hl} re-fits the model with persistence constrained to give shorter half-lives. Faster volatility dynamics reduce the number of too-fat years only slowly, from 10 to 6, never fix the 12 too-thin years, and cost heavily in likelihood: halving the half-life to 34 days lowers the log-likelihood by 56, and a half-life of 6.6 days lowers it by more than 1,000. It is the constant-$\nu$ assumption that fails.

\begin{table}[ht]\centering\small
\caption{GJR-GARCH-$t$ with constrained half-life of volatility shocks: loss in log-likelihood relative to the unconstrained fit, and number of years, out of 100, whose standardized lepto ratio rejects the model's $t(5.94)$ null at 5\% (two-sided) with tails too fat or too thin.}\label{tab:hl}
\begin{tabular}{lcccc}\toprule
Half-life (trading days) & 64 (fitted) & 34 & 13.5 & 6.6\\\midrule
Change in log-likelihood & 0 & $-56$ & $-447$ & $-1{,}017$\\
Years too fat / too thin & 10 / 12 & 9 / 12 & 7 / 12 & 6 / 12\\\bottomrule
\end{tabular}
\end{table}

\paragraph{Within-year versus across-year volatility.} Pooled over 1926--2026, the lepto ratio of raw returns is 57.8\%, $z=104$ against a Gaussian null simulated for 26,274 days. For the GARCH-standardized series it is 44.4\% (GJR-$t$: 44.1\%, $z=38$). Relative to the Gaussian level, standardization removes about 61\% of the pooled excess, against 25--31\% within years. Most of the pooled 58\% of \citet{Polimenis2024} is thus a mixture-of-variances effect across years \citep{Clark1973}, whereas within a year about 70--75\% of the excess reflects fat-tailed innovations, the conditional Student-$t$ tails of \citet{Bollerslev1987} recovered here from a model-free tree decomposition.

\paragraph{The law of total cumulance.} The gap between pooled and annual measures can be decomposed for the fourth cumulant. With day-weighted expectations over years, the law of total cumulance \citep{Brillinger1969} gives
\begin{equation}\label{eq:ltc}
\kappa_4^{\text{pool}}=\mathrm E[\kappa_{4,y}]+3\,\mathrm{Var}(\sigma^2_y)+(\text{terms involving annual means}),
\end{equation}
here $21.75=15.38+6.17$, with the mean terms below 1\%. Since $\kappa_{4,y}=\kappa_y\sigma_y^4$ and $\mathrm E[\sigma_y^4]=(\mathrm E[\sigma_y^2])^2(1+c^2)$, where $c^2=\mathrm{Var}(\sigma^2_y)/(\mathrm E[\sigma^2_y])^2$, dividing by the squared pooled variance gives
\begin{equation}\label{eq:kpool}
\kappa^{\text{pool}}\approx\tilde\kappa\,(1+c^2)+3c^2,\qquad \tilde\kappa=\mathrm E[\kappa_y\sigma_y^4]/\mathrm E[\sigma_y^4] .
\end{equation}
Pooled excess kurtosis is thus driven by average annual excess kurtosis $\tilde\kappa$ (weighted toward high-variance years) and three times the variance of annual variance, which acts directly and by amplifying $\tilde\kappa$. With $c^2\approx1.5$ and $\tilde\kappa\approx4.5$, the pooled 16.1 splits into about 4.6 from the direct term, 6.9 from amplification and 4.5 from $\tilde\kappa$, against a simple annual average of 3.6: cross-year dispersion of variance accounts for about 78\% of pooled excess kurtosis. The same mechanism operates on Geary's ratio: with nearly equal annual means, $1-G^2_{\text{pool}}\approx1-(\mathrm E[\mathrm{MAD}_y])^2/\mathrm E[\sigma_y^2]=0.587$, against an annual average of 0.466, and the pooled lepto ratio (0.578) lies just below this bound, as Lemma~\ref{lem:geary} requires.

\section{Discussion, robustness and further hypotheses}\label{sec:disc}
The 1-bit lepto ratio is thus a tree-based, scale-free measure of tail weight, anchored at $1-2/\pi$ and bounded by $1-G^2$, whose gap below the bound shows how strongly a cluster of crash days stands apart; applied to ex-ante standardized returns, it isolates the jump-like component from changing volatility. Three caveats apply. First, each $\sigma_t$ uses only past returns, but the GARCH parameters are estimated on the full sample; an expanding window is a stricter check. Second, 1987 dominates any moment-based statistic; our main conclusions rest on the lepto ratio itself, on Geary's ratio and on rank-based tests, which are much less sensitive to a single day (Section~\ref{sec:compare}). Third, with 100 annual observations, inference on cross-year regressions is limited, and the paired tests treat the annual differences as independent, although Figure~\ref{fig:ts} shows decade-long regimes; Newey--West or block-bootstrap paired tests are a natural check.

Further testable propositions follow. (i) \emph{Structural stability}: Bai--Perron \citeyearpar{BaiPerron1998} tests would show whether the regimes in Figure~\ref{fig:ts} are breaks. (ii) \emph{Time-varying tails}: a score-driven Student-$t$ model with time-varying $\nu$, or GARCH with jumps, would test whether the 22 rejecting years are captured once tail shape can move. (iii) \emph{Information content}: whether a high lepto ratio predicts volatility, extreme-day frequency or the equity premium, with \citet{NeweyWest1987} standard errors. (iv) \emph{Deeper trees}: extending Lemma~\ref{lem:gauss} to depth two, where the optimal Gaussian quantizer has four levels \citep{Max1960}, would benchmark the 26.3\% 2-bit ratio of \citet{Polimenis2024}.

\section{Conclusion}\label{sec:concl}
Lepto-variance \citep{Polimenis2022,Polimenis2024} measures the part of sample variance that no regression tree of a given depth can explain. We show that the Gaussian lepto ratio is the constant $1-2/\pi$ of \citet{Cox1957}, and prove that the lepto ratio never exceeds one minus the squared Geary ratio. Across 100 fiscal years of daily U.S.\ market returns, the annual ratio averages 45\%, exceeds the Gaussian benchmark in 88 years, and is explained by tail weight rather than by volatility, skewness or time. Ex-ante GARCH standardization removes only a quarter to a third of the within-year excess, whereas most of the pooled 58\% reflects volatility differences across years. The remainder matches Student-$t$ innovations with about six degrees of freedom on average, but departs from them in 22 years, and faster volatility dynamics do not remove these departures: tail shape itself varies over time. Within a year, lepto-variance captures the intrinsic, jump-like fat tails of daily shocks, supporting its use as a simple, model-free measure of tail risk alongside variance.

\begin{appendices}
\section{Proof of Lemma~\ref{lem:gauss}}\label{app:proof}
By location--scale invariance take $Z\sim N(0,1)$ with density $\varphi$ and distribution function $\Phi$. For a split at $z$, $p=\Phi(z)$. Since $\varphi'(t)=-t\varphi(t)$, the child means are $-\varphi(z)/\Phi(z)$ and $\varphi(z)/[1-\Phi(z)]$, so $d(z)=\varphi(z)/\{\Phi(z)[1-\Phi(z)]\}$ and
\begin{equation}
B(z)=\Phi(z)[1-\Phi(z)]\,d(z)^2=\frac{\varphi(z)^2}{\Phi(z)[1-\Phi(z)]}.
\end{equation}
Let $\lambda(t)=\varphi(t)/[1-\Phi(t)]$ be the inverse Mills ratio. By symmetry $\varphi(z)/\Phi(z)=\lambda(-z)$, and differentiating $g(z)=\ln B(z)$ gives
\begin{equation}
g'(z)=-2z+\lambda(z)-\lambda(-z)=-2z+\int_{-z}^{z}\lambda'(t)\,dt .
\end{equation}
For the truncated normal, $\operatorname{Var}(Z\mid Z>t)=1-\lambda(t)[\lambda(t)-t]$, so $\lambda'(t)=\lambda(t)[\lambda(t)-t]=1-\operatorname{Var}(Z\mid Z>t)$. Truncation strictly lowers the variance of a normal but leaves it positive, so $0<\lambda'(t)<1$. Hence $g'(z)<0$ for $z>0$ and, by symmetry, $g'(z)>0$ for $z<0$: $z=0$ is the unique maximizer. There $\varphi(0)^2=1/(2\pi)$ and $\Phi(0)[1-\Phi(0)]=1/4$, so $\mu_1^2=B(0)=2/\pi$ and $\lR=1-2/\pi$, with child means $\pm\varphi(0)/(1/2)=\pm\sqrt{2/\pi}$. \qed
\end{appendices}

\end{document}